\documentclass[10pt,a4paper,twocolumn,showkeys,showpacs]{revtex4-2}

\usepackage{mathptm}
\usepackage{graphicx} 
\usepackage{amsmath,amssymb} 
 \begin{document}
\title{Modulational instability and discrete breathers in dipolar Bose-Einstein condensates with quantum fluctuation}
\author{Sk Siddik}\email{skdrsiddik27@gmail.com}
\author{Golam Ali Sekh}\email{skgolamali@gmail.com}
\affiliation{Department of Physics, Kazi Nazrul University, Asansol-713340, W.B., India  }  
\begin{abstract} 
We consider dipolar Bose–Einstein condensates with quantum fluctuation in  deep optical lattice. The presence of quantum fluctuation  gives rise to quantum droplets through the mechanism of modulational instability. Within the framework of a modified Gross–Pitaevskii equation, we analyze the modulation instability (MI) spectrum using deterministic method. The modulation instability gain first increases with wave number and then decreases after reaching a peak value. The variation of peak value of the gain with mean-field interaction shows a trend opposite to that with quantum fluctuation. We investigate the influence of dipole–dipole interaction. It shows that the bandwidth and peak value of local modulational gain spectrum decreases asymptotically due to dipole-dipole interaction. We also study properties of  discrete droplet breather and examine it stability by calculating eigenvalue spectrum. We find that  dipole-dipole interaction plays a significant role in the stability of odd and even bright quantum droplets.
\end{abstract} 
\maketitle  
\section{introduction}  
 The experimental realization of quantum droplets (QDs) in a dipolar  Bose–Einstein condensates(BECs) is a major breakthrough that has opened new directions in both theoretical and experimental studies of low-temperature physics.  QD is a self-bound quantum state that arises from delicate balance between attractive mean-field and repulsive beyond mean-field interaction. Experimental generation of QDs has been reported in dipolar BECs of chromium ($^{52}{\rm Cr}$), dysprosium ($^{164}{\rm Dy}$) and erbium ($^{168}{\rm Er}$)\cite{z1,z2,z3,z4}.  
       
Modulational instability is a mechanism which is used to generate localized structures like solitons, rogue wave and QDs.  Due to  MI, a steady wave train becomes unstable to small perturbations, leading to the growth of modulations and the eventual formation of localized wave packets \cite{a1}. The phenomenon of MI was first predicted by Benjamin and Feir for waves in deep water and electromagnetic waves in nonlinear media with cubic nonlinearity by Besapalov and Talanove \cite{z5, z6}.  In the framework of the  mean-field approach MI is a fundamental nonlinear phenomenon that observed in  plasma physics \cite{z7}, nonlinear optics \cite{z8}, and  in the formation of long Josephson junction \cite{z9,z10}.  The  MI in a BEC has been  confirmed experimentally \cite{b1,b2,b3,b4}. Experimental investigations of MI in  BEC have been conducted also in optical lattice \cite{z11, z12}.

The MI is present  both in continuous and discrete nonlinear systems where nonlinearity and dispersion interact \cite{a2}. Typically, instability happens  in nonlinear Schrodinger-type systems when nonlinearity is focusing and modulation wavenumber remains below a threshold value. This instability makes the plane wave unstable and  generate self-localized structure.  The self-localized structure arising in discrete system due to interplay non-linear effect and lattice coupling is often called discrete breather. Discrete breathers appear in various physical systems, such as nonlinear optical waveguide arrays, DNA and protein molecules, and Josephson junction arrays. With the help of discrete breathers we can explain the localization of light, vibrational energy, and other excitation in discrete systems. In Bose–Einstein condensates (BECs) trapped in deep optical lattices, discrete breathers can arise due to the interplay between lattice discreteness and nonlinear interactions. However, in the presence of Lee–Huang–Yang (LHY) quantum corrections, the localized excitation can form quantum droplets.

 Our objective in this paper is to study modulation instability and dynamics of discrete QD breathers in dipolar BECs  embedded in deep optical lattice potential within the framework of modified discrete Gross-Pitaevski equation (mDGPE). We calculate dispersion relation  and gain spectrum of the system and calculate wavenumber corresponding to the maximum MI gain. It is seen that the gain spectrum is influenced by variations of mean-field interaction and quantum fluctuation. Interestingly, the changes of gain spectra with mean-field and quantum fluctuation show diametrical opposite behavior. This spectrum depends sensitively on the dipole-dipole interaction. Particularly, the maximum MI gain  increases with the increases of DDI.  This lattice system holds both even and odd bright QD breathers. We study the effect of DDI on the even and odd bright QD breather using page approximation and show that the DDI plays significance role in the localization of breather QDs.  
		 	
In section II, we present a theoretical model to describe the modulation instability of quantum droplet in quasi-one-dimensional dipolar Bose-Einstein condensation with cubic-qunitic nonlinear interaction. Assuming far-field approximation, we find dispersion relation of the system in terms of wave number and amplitude and then calculate gain spectrum.  In section III, we study the gain spectrum with wave number for different values of cubic-quintic interaction and quantum fluctuation. We  also consider the effect of dipole-dipole interaction on gain spectrum. Specifically, we see that  the maximum MI gain increases in presence of DDI. In section IV, we consider strongly localized discrete QD breathers using Page method and analyze stability of even and odd breathers. In section V, we make some concluding remarks. 
		
\section{Theoretical model and MI analysis}  
The dynamics of quantum droplets in dipolar quasi-one-dimensional Bose–Einstein condensates (Q1D BECs) are governed by a modified Gross–Pitaevskii equation (mGPE), which incorporates the effects of quantum fluctuations through the Lee–Huang–Yang (LHY) correction, together with an effective three-body interaction. Within the quasi-one-dimensional approximation, the effective mGPE can be expressed as \cite{f12a, f13, f14, f15}
\begin{eqnarray}
i\hbar\frac{\partial\psi}{\partial t}&=&-\frac{\hbar^{2}}{2m}\frac{\partial^{2}\psi }{\partial x^{2}} - g|\psi|^{2}\psi+g_{1} |\psi|^{3}\psi\nonumber \\
&+&g_{2}|\psi|^4 \psi+V_{ext}(x)\psi +\phi_{dd}\psi.
\label{Eq1}
\end{eqnarray}   
Here, $\psi$ is the order parameter of the condensate. The parameters $g$, $g_{1} $ and $g_{2}$  stand for the strengths of  mean-field interaction, quantum fluctuation, quintic interaction  respectively. The dipolar potential $\phi_{dd}$  given by  
\begin{equation}
\phi_{dd}=\int dx' V^{1D}_{dd}(x-x')|\psi(x',t)|^{2} 
\label{eq3aa}
\end{equation}  
is a non-local potential. In Eq.(1) have used  $\omega<<\omega_{\perp}$ where $\omega_{\perp}$ and $\omega$ represent respectively trapping frequency in the transverse and longitudinal  directions. Under the condition that the energy per particle of the axial direction is much smaller than the transverse level spacing $\hbar\omega_{\perp}$, one can assume that the particles stay in the ground state of the transverse harmonic oscillator, $exp\left[\frac{-\left(y^{2}+z^{2} \right) }{2l_{\perp}} \right]/\left(l_{\perp}\sqrt{\pi} \right)  $ with $l_{\perp}=\sqrt{\frac{\hbar}{\left(m\omega_{\perp} \right) }}$. Integrating over the transverse direction yields the effective one-dimensional DDI \cite{f15a,f16,f17}. 
\begin{equation}
V^{1D}_{dd}\left(x-x' \right) =U_{dd}\tilde{V}_{dd}\left(|x-x'|/l_{\perp} \right).  
\end{equation}  
Here $U_{dd}=\frac{C_{dd}\left[1+3\cos(2\theta) \right] }{32 \pi l^{3}_{\perp}}$ and
\begin{equation}
\tilde{V}_{dd}\left(x \right) =\left[ \frac{2|x|}{l_{\perp}}-\sqrt{2\pi}\left(1+\frac{x^{2}}{l^{2}_{\perp}} \right)e^{\frac{x^{2}}{l^{2}_{\perp}}} \rm{erfc}\left(\frac{|x|}{\sqrt{2}l_{\perp}} \right) \right]+\frac{8l_{\perp}}{3}\delta(x),  
\label{aa}
\end{equation} 
where ${\rm erfc}$ is the complementary error function. In the far-field limit $|x-x'|>>l_{\perp}$ and  Eq.(\ref{aa}) gives 
\begin{equation}
\tilde{V}_{dd}\approx \frac{2 l^{3}_{\perp}}{\left|x-x' \right|^{3} }.
\end{equation} 
For short-range approximation $x\rightarrow x'$, $\tilde{V}_{dd}\approx\frac{8l_{\perp}}{3}\delta(x)$. Under this approximation, Eq.(\ref{eq3aa}) reduces to an effect two-body contact interaction $C_{\rm dip}$ and, therefore, one can replace $g$ in Eq.(\ref{Eq1})  by $g_{e}=g+C_{\rm dip}$ that include the effects of both two-body and dipole interactions. In Eq.(\ref{Eq1}), $V_{\rm ext}$  representing trapping potential is given by 
\begin{equation}
V_{ext}(x)=\frac{1}{2}m\omega^{2}x^{2}+ V_{0}\cos^{2}\left( x \right), 
\end{equation} 
where, $V_{0}$ is the depth of the lattice potential.
		
We define the following  variables, 
 $$l_{\perp}=\sqrt{\frac{\hbar}{m\omega_{\perp}}},\,\tilde{x}=\frac{x}{l_{\perp}},\, \tilde{t}=\omega_{\perp} t \,{\rm and} \,\tilde{\psi}=\psi l^{\frac{1}{2}}_{\perp}$$
such that Eq.(\ref{Eq1}) becomes dimensionless. Here $\omega$, $l_{\perp}$ are transverse trapping  frequency which is typical $10$ time larger than longitudinal frequency and characteristic length scale corresponding to $\omega_{\perp}$. In terms of these  variables Eq.(\ref{Eq1}) is given by  
\begin{eqnarray}
i\frac{\partial\psi}{\partial t}&+&\frac{1}{2}\frac{\partial^{2}\psi}{\partial x^{2}} + g|\psi|^{2}\psi -g_{1} |\psi|^{3}\psi -g_{2}|\psi|^{4}\psi \\  \nonumber
&-& V_{ext}\psi -\phi_{dd}\psi=0.
\label{Eq31}
\end{eqnarray} 
The parameters in Eq.(7)  are given by  
\begin{eqnarray}
\tilde{g}=\frac{g}{\hbar\omega l_{\perp}},\tilde{g}_{1}=\frac{g_{1}}{\hbar\omega l^{\frac{3}{2}}_{0}},
			\tilde{U}_{dd}=\frac{U_{dd}}{\hbar\omega l_{\perp}},\tilde{V}_{ext}=\frac{V_{ext}}{\hbar\omega_{\perp}},
			\tilde{g}_{2}=\frac{g_{2}}{\hbar\omega_{\perp}l^{2}_{\perp}}.\nonumber
\end{eqnarray}
Note that, in Eq.(7), we have omitted tildes for convenience of presentation.  
		
	The continuous Gross–Pitaevskii equation can be reduced to a discrete nonlinear model using the tight-binding approximation. When a Bose–Einstein condensate (BEC) is loaded into a sufficiently deep periodic optical lattice, the atoms become localized within individual lattice sites, and the potential barriers between adjacent sites suppress intersite tunneling. In this regime, the condensate dynamics are predominantly governed by the lowest-energy Bloch band, and the wave function can be approximated by a superposition of localized Wannier functions \cite{f18,f19}. Under these conditions, the continuous condensate wave function can be expressed as
\begin{equation}
\psi\left(x,t \right) =\sum_{n} \psi_{n}(t) \,\,w\left(x-an \right), 
\end{equation} 
where $\psi_{n}(t)$ are time-dependent complex amplitude associated with the $n$-th lattice site, $w\left(x-an \right) $ is the Wannier function localized around the site $x=an$, with a being the lattice spacing. The external potential $V(x)=V(x+L)$ is periodic function with period $L$. Substituting this expansion into the continuous Gross–Pitaevskii equation and projecting onto the Wannier basis yields a discrete nonlinear evolution equation, often called discrete non-linear Schr\"onger equation (DNLS), governing the dynamics of the condensate amplitudes. The resulting model provides a framework for investigating the interplay between inter site tunneling, nonlinear interactions, and the formation and stability of discrete quantum droplets \cite{f19,f20,f21}.
\begin{eqnarray}
i\frac{\partial \psi_{n}}{\partial t}&+&J\left(\psi_{n+1}+\psi_{n-1} \right)+U|\psi_{n}|^{2}\psi_{n}-U_{1} |\psi_{n}|^{3}\psi_{n}\\ \nonumber 
		&-&U_{2}|\psi_{n}|^{4}\psi_{n}+\sum_{m\neq n}\left(\frac{\tau_{dd}}{|m-n|^{3}} \right) |\psi_{m}|^{2}\psi_{n}=0, 
\label{eq91} 
\end{eqnarray} 
where $J=-\int w_{n}^{*}(x)\left[-\frac{1}{2}\frac{\partial^{2}}{\partial x^{2}} +V_{ext}(x) \right]w_{n+1}(x) $ is the hopping rate between the lattice sites, $U=g\int |w(x)|^{4}dx$ represents the on-site interaction, $U_{1}=g_{1}\int |w(x)|^{5}dx$ this term stabilizes quantum droplet, $U_{2}=\int |w(x)|^{6}dx$ and $\tau_{dd}=\frac{C_{dd}\left[1+3 \cos(2\theta) \right] }{8\pi a^{3}}$ describes the inter-site interaction arising from the long range dipole-dipole interaction. 
		
\subsection{Modulation instability analysis}
The stationary carrier wave solution of the DNLS equation in  Eq.(9)  is a plane wave and it is given by 
\begin{equation}
\psi_{n}(t)=\psi_{0} e^{i\left(qn-\mu t \right)}. 
\label{eq10a}
\end{equation}
Where $q$ is the carrier wave vector, $\mu$ is the chemical potential of the condensate atoms. Putting  Eq.(\ref{eq10a}) into Eq.(9), we have 
\begin{equation}
\mu=-2J \cos(q)-U\psi^{2}_{0}+U_{1} \psi^{3}_{0}+U_{2}\psi^{4}_{0}-S\tau_{dd}\psi_{0}^{2}.
\end{equation} 
Here $S=\sum_{r\neq 0}\, (1/{|r|^{3}})=2\zeta(3)$, where $\zeta(3)$ is a Riemann zeta function. To analysis modulational instability of the system, we consider the following perturbation the plane-wave solution
\begin{equation}
\psi\left(x,t \right) = \left[\psi_{0}+\epsilon_{n}  \right]e^{i\left(qn- \mu t \right)}.
\label{eq8}
\end{equation}  
Here, $\epsilon_{n}\ll\psi_{0} $ and assume the perturbation ($\epsilon_{n}$) of the form as given below. 
\begin{equation}
\epsilon_{n} = u e^{i\left(Kn-\Omega t\right) }+v^{*} e^{-i\left(Kn-\Omega^{*} t \right)}, 
\label{eq9}
\end{equation}   
with $K$ being the modulation wave vector and the  $u$ and $v$ to be determined, and  $\Omega$ is the  perturbation frequency. Using Eq.(12) in Eq.(9) (neglecting the terms  $\sim \mathcal{O}(\epsilon^{2})$), we get the following linear system
\begin{eqnarray}
i\frac{\partial\epsilon_{n}}{\partial t}&+&J\left( e^{iq}\epsilon_{n+1}+e^{-iq}\epsilon_{n-1}\right)+\alpha\epsilon_{n}+\beta\epsilon^{*}_{n}\\
&+&\tau_{dd}\psi^{2}_{0} \sum_{m\neq n}\frac{\epsilon_{m}+\epsilon^{*}_{m}}{|m-n|^{3}}=0,\nonumber
\end{eqnarray} 
with $\alpha=\mu+2U\psi^{2}_{0}-\frac{5}{2}U_{1}\psi^{3}_{0}-2U_{2}\psi^{4}_{0}+\tau_{dd}\psi^{2}_{0}S$ and $\beta=U\psi^{2}_{0}-\frac{3}{2}U_{1}\psi^{3}_{0}-2U_{2}\psi^{4}_{0}$. Using Eq.(11) we eliminate $\mu$ and  find a simpler relation $\alpha=\beta-2J\cos(q)$. Then substituting Eqs.(13) in  Eq.(14), we obtain the following relations
\begin{equation}
\left(\Omega+A \right)u +Bv=0, 
\label{eq15}
\end{equation}
\begin{equation}
Bu+\left( -\Omega+C\right)v=0. 
\label{eq16} 
\end{equation} 
Combining  Eqs.(\ref{eq15}) and (\ref{eq16}), we find a dispersion relation which is given by 
\begin{equation}
\Omega^{2}-\left(C-A \right) \Omega-\left(AC-B^{2} \right) =0.
\end{equation} 
This allows us to calculate the perturbation frequencies.
\begin{equation}
\Omega_{\pm}=\frac{(C-A)\pm\sqrt{\left(C+A \right) ^{2}-4B^{2}}}{2}.
\end{equation} 
Here, $A=\alpha+2J\cos(K+q)+\tau_{dd}\psi^{2}_{0}S_{K}$, $\,\,\,B=\beta+\tau_{dd}\psi^{2}_{0}S_{K}$ and $C=\alpha+2J\cos\left(K-q \right)+\tau_{dd}\psi^{2}_{0}S_{K}$.  
If $A$, $B$ and $C$ are real, instability occurs when the quantity inside the square root is negative i.e., $\left(C+A \right) ^{2}-4B^{2}<0 $. Hence
\begin{equation}
	 G(K)=Im(\Omega_{\pm})=\pm \frac{1}{2}\sqrt{4B^{2}-\left(A+C \right)^{2}},
\end{equation}
and, therefore, modulation instability gain spectrum is 
\begin{equation}
G^{2}(K)=4J\cos(q)\sin^{2}\left( \frac{K}{2}\right) \left[2X-4J\cos(q)\sin^{2}\left( \frac{K}{2}\right) \right]. 
\label{eq20a}
\end{equation}  
with 
\begin{equation}
X=U\psi^{2}_{0}-\frac{3}{2}U_{1}\psi^{3}_{0}-U_{2}\psi^{4}_{0}+\tau_{dd}\psi^{2}_{0}S. 
\label{eq20aa}
\end{equation} 
and 
\begin{equation}
S=2\sum^{\infty}_{r=1}\frac{\cos(Kr)}{r^{3}}.
\end{equation}
Understandably, Eq.(20) gives a general expression for the  MI gain spectrum which includes the effects of quintic nonlinearity, DDI and quantum fluctuation. 
	 
\section{Effect of quantum fluctuation and DDI on gain spectrum}  
In this section, we consider the case of non-dipolar BECs.  The MI gain spectrum for non-dipolar case ($\tau_{dd}=0$) is given by
\begin{equation}
G^{2}(K)=4J\cos(q)\sin^{2}\left( \frac{K}{2}\right) \left[2X_{0}-4J\cos(q)\sin^{2}\left( \frac{K}{2}\right) \right].  
\end{equation}
where
\begin{equation}
X_{0}=U\psi^{2}_{0}-\frac{3}{2}U_{1}\psi^{3}_{0}-U_{2}\psi^{4}_{0}.
\end{equation}    
At the critical value of the wave number $K=K_c$, the MI  gain $G^{2}(K)=0$ and thus from (23) we get  
\begin{equation}
K_{c}=2n\pi\,\,{\rm or}\,\,2\sin^{-1}\sqrt{\frac{X_{0}}{2J\cos(q)}}.
\end{equation} 
It corresponds to the threshold value where a transition in the MI gain spectrum from unstable to stable region occurs. The value of  wave number ($K=K_{max}$)  corresponding to maximum of in MI gain spectrum
\begin{equation}
K_{max}=2\sin^{-1}\sqrt{\frac{X_{0}}{4J\cos(q)}}
\end{equation}
is associated with the most unstable mode. This mode experiences the highest amplification or growth rate among all possible perturbations. This  wave number $K_{max}$ gives  boundary of the unstable region and thus $K_c<K_{max}$. 
	
\begin{figure}[h] 
\includegraphics[scale=0.33]{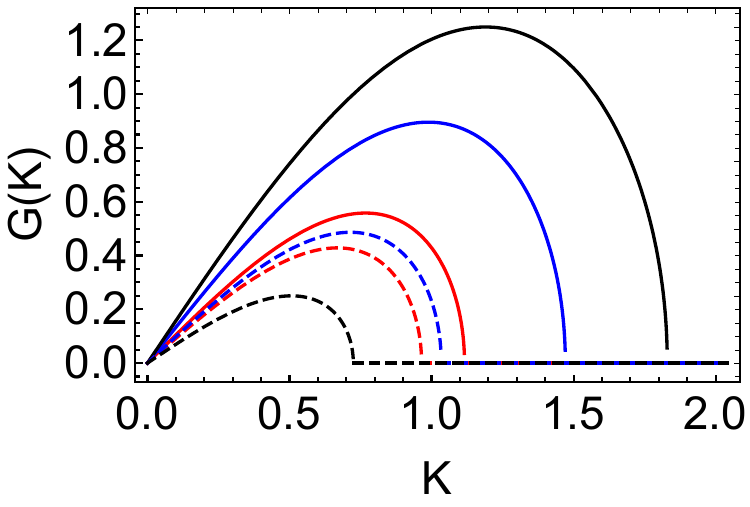}	
\includegraphics[scale=0.33]{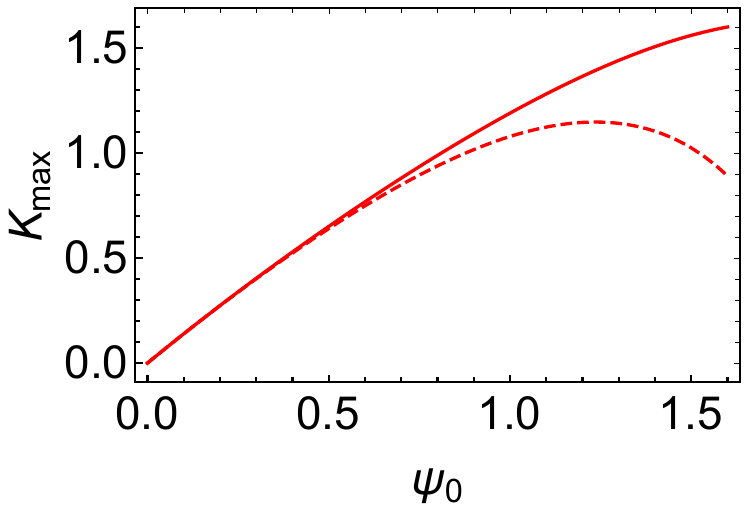}	
\centering
\caption{Left panel: The variation of gain spectrum with wave vector in absence of dipole-dipole interaction for different values of amplitude $\psi_{0}$. Here, black solid curve is drawn for $\psi_{0}=1$, blue solid curve is drawn for $\psi_{0}=0.8$ and red solid curve is drawn  for $\psi_{0}=0.6$. For each cases $J=1.0,\, U=2.0,\, U_{1}=0.5,\,U_{2}=0.0,\,q=0.1$ and $\tau_{dd}=0$. Right panel: Variation of $K_{max}$ with amplitude $\psi_{0}$. In both panel dashed lines are drawn in presence of quintic interaction ($U_{2}=0.5$).}
\label{fig1}
\end{figure}

With a  view to find the effect of background amplitude ($\psi_{0}$) on the modulation instability. We plot $G(K)$ with $K$ in Fig.\ref{fig1} for different values of $\psi_{0}$. For very small value of  $\psi_{0}$, the system remains stable and no unstable mode exists.  
	\begin{figure}[h]
		\includegraphics[scale=0.19]{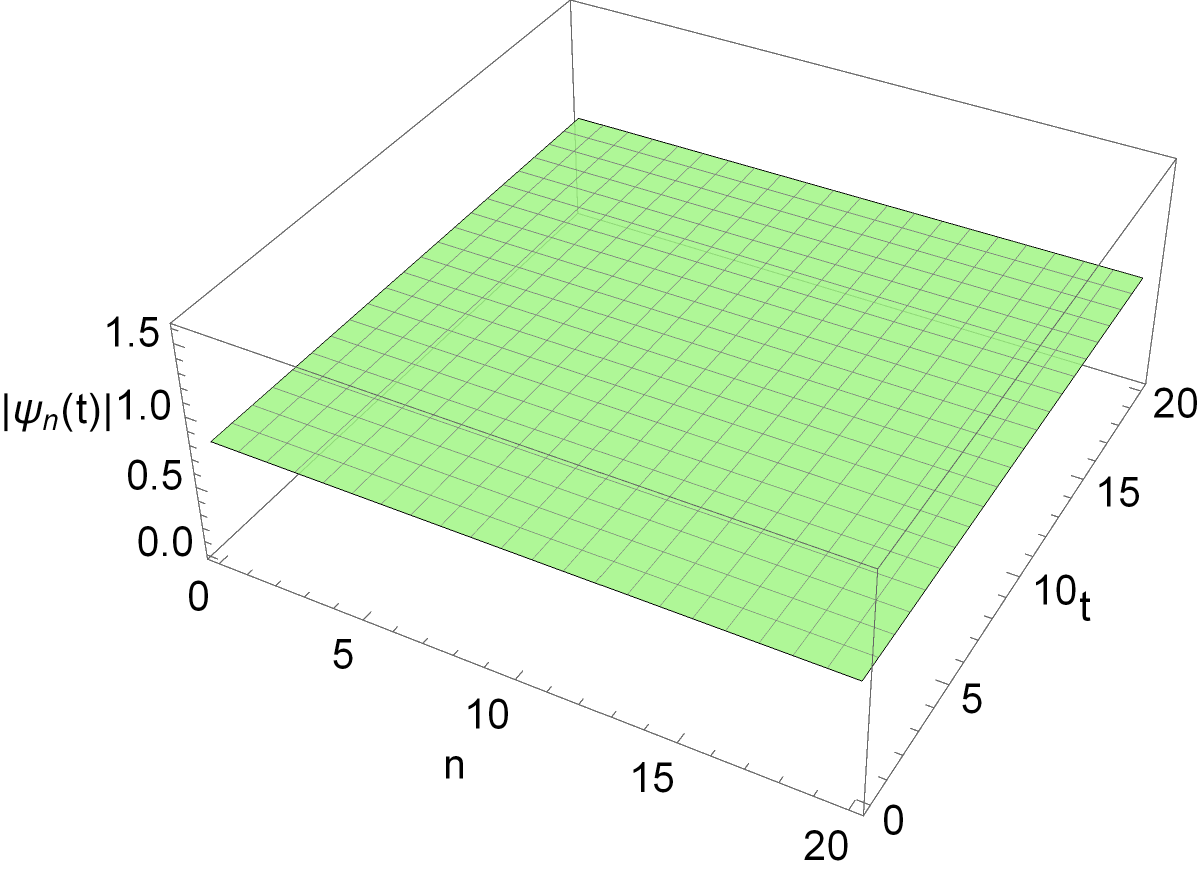}	
		\includegraphics[scale=0.30]{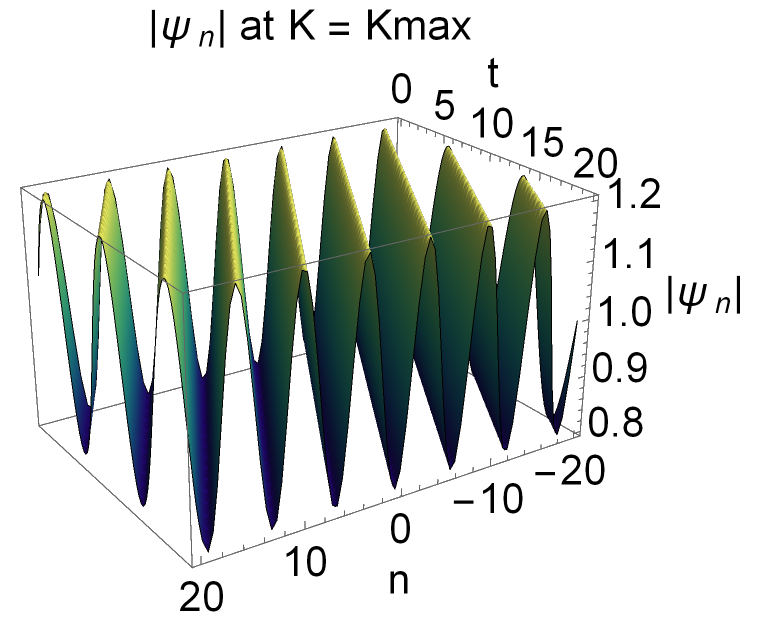}	
		\centering 
		\caption{Left panel: Variation of $|\psi|$ vs $n$ with time without perturbation. Right panel: Variation of $|\psi|$ vs $n$ with time having small perturbation at $K=K_{max}$.} 
		\label{fig1a}
	\end{figure} 
	As $\psi_{0}$  increases, MI sets in the system and bell-shaped gain profile is developed within a finite band of wave numbers. The instability bandwidth and the maximum MI gain both increase with $\psi_{0}$, indicating faster growth of perturbations. Particularly, the wave number shifts toward higher values for maximum instability. However, the wavelength for maximum instability becomes gradually shorter as $\psi_{0}$ increases (right panel of Fig.\ref{fig1}). Thus, a larger value of $\psi_{0}$ needs higher $K$ value for faster formation of localized structures. However, in presence of quintic interaction (QI) both $G(K)$ and $K$ decrease but trends remain unchanged. It is obvious from the  left panel that $K_{max}$ increases up to a certain value and then decreases. We get similar trends in presence of the QI but the value of $K_{max}$ is relatively small (right panel). In Fig.2, we explicitly show the growth of small perturbation due to MI. In particular, it shows that a plane wave at $K=K_{max}$ grows when it is perturbed (right panel).  
	\begin{figure}[h]
		\includegraphics[scale=0.33]{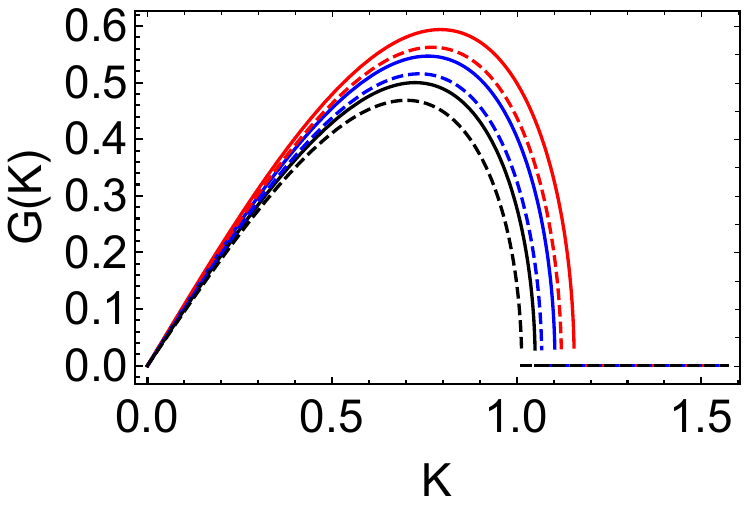}	 
		\includegraphics[scale=0.33]{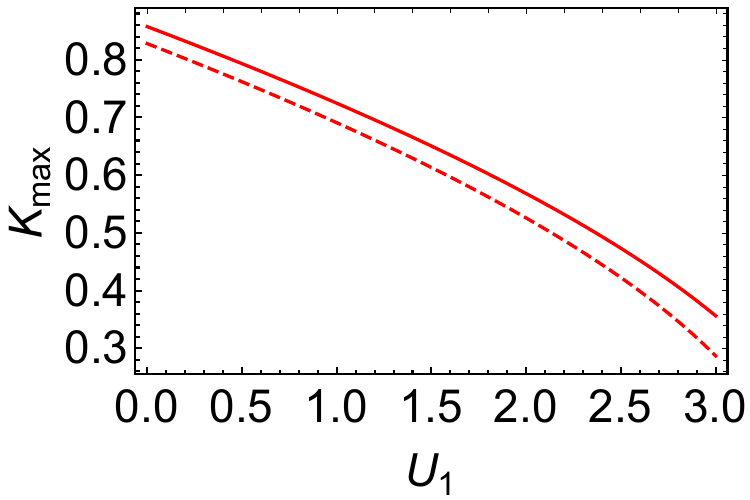}	 
		\caption{ left panel: The variation of gain spectrum with wave vector in absence of dipole-dipole interaction for different values of quantum fluctuations. Here, black solid curve is drawn for $U_{1}=1$, blue solid curve is drawn for $U_{1}=0.75$ and red solid curve is drawn for $U_{1}=0.5$. For each case, we take $J=1,\,U=2.75,\, U_{2}=0,\, \phi_{dd}=0$ and $\psi_{0}=0.5$. All the dashed curves are drawn in presence of quintic interaction (QI) with $U_{2}=0.5$ keeping other parameters same. Right panel: The variation of $K_{max}$ with quantum fluctuation ($U_{1}$) in presence and absence of QI, solid and dashed curves respectively.} 
		\label{fig2}
		\centering
	\end{figure}  
	
	With  view to check the dependence of quantum fluctuation ($U_{1}$) on the gain spectrum, we fix background amplitude $\psi_{0}$ and calculate  the MI gain spectrum  varying quantum fluctuation. The result is displayed  (Fig.\ref{fig2}). It is clear that gain decreases as we increase quantum fluctuation. Decrease of $U_{1}$ increases both the maximum gain and the width of the unstable wave-number band. This indicates suppression of shorter-wavelength modulations. Physically, the quantum fluctuation term acts as a nonlinear pressure that counterbalances cubic self-focusing. The wave number corresponding to maximum MI gain for fixed values of $U,\, U_{2}$ and $\psi_{0}$ decreases with $U_{1}$. Particularly, $K_{max}$ becomes zero for relatively larger value of $U_{1}$. Thus, the MI is completely suppressed for a relatively larger value of $U_{1}$.  
	\begin{figure}[h] 
		\includegraphics[scale=0.33]{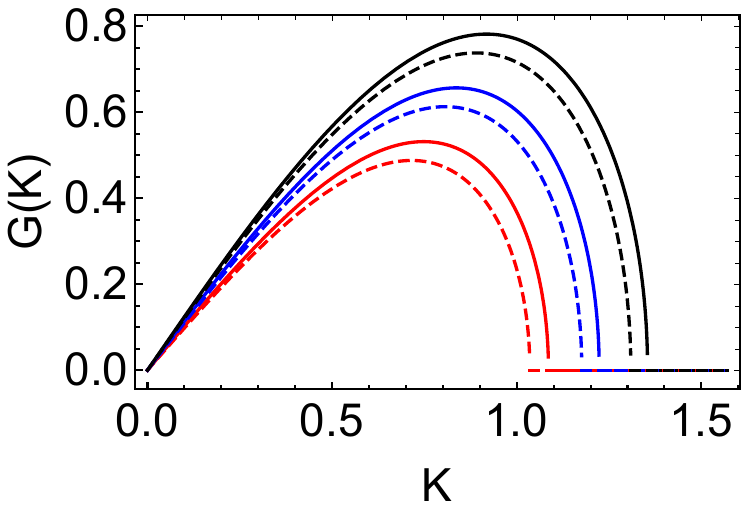}	
		\includegraphics[scale=0.33]{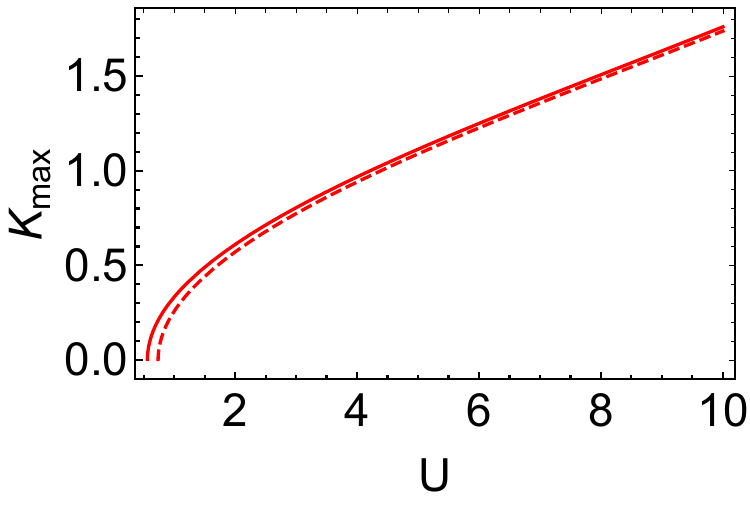}	
		\centering
		\caption{Left panel: The variation of gain spectrum with wave vector in absence of DDI for different values of mean-field strength. Here, black curve is drawn for $U=3.5$, blue curve is drawn for $U=3.0$ and red curve is drawn for $U=2.5$. For each case, we take $J=1,\,q=0.1,\, U_{1}=0.5,\,U_{2}=0,\, \phi_{dd}=0$ and $\psi_{0}=0.5$. All the dashed curves are drawn in presence of quintic interaction(QI) with $U_{2}=0.7$. Right panel: The variation of $K_{max}$ with mean-field interaction ($U$), solid and dashed curves in absence and present of QI respectively.}
		\label{fig3}
	\end{figure}  
	
	 The area under $G-K$ curve describing MI gain with $K$ increases  with the larger value of mean-field interaction ($U$) for fixed values of $U_{1},\, U_{2}$ and $\psi_{0}$. It indicates that a larger value of $U$ offers a wider range of $K$ values for observing MI (left panel, Fig.\ref{fig3}). Therefore, by adjusting $U$ value, one can achieve MI in the broader $K$ range. The MI growth rate and $K_{max}$ increases as nonlinear coefficient $U$ increases (right panel). Note that MI gain for different values of $U$ and $U_{1}$  show diagonally opposite trend. In Figs.3 and 4, the effects of quintic non-linearity are shown using dashed lines by taking $U_{2}\ne 0$. In  both the cases we see that maximum value of gain spectrum and area under the $G-K$ curve decreases due to quintic non-linearity.   
	     
 \subsection{ Effects of  DDI on modulation instability} 
In presence of DDI, $\tau_{dd}\neq 0$ and thus $K_c=2 \sin^{-1}\sqrt{\frac{X}{2 J \cos q}}$ and $K_{max}=2 \sin^{-1}\sqrt{\frac{X}{4 J \cos q}}$, where $X$ is given in Eq.(21). Using Eq.(\ref{eq20a}), we plot MI gain spectrum in Fig.5. We see that, in presence of both DDI,  the MI gain spectra gets modified.   
		\begin{figure}[h]
			\includegraphics[scale=0.33]{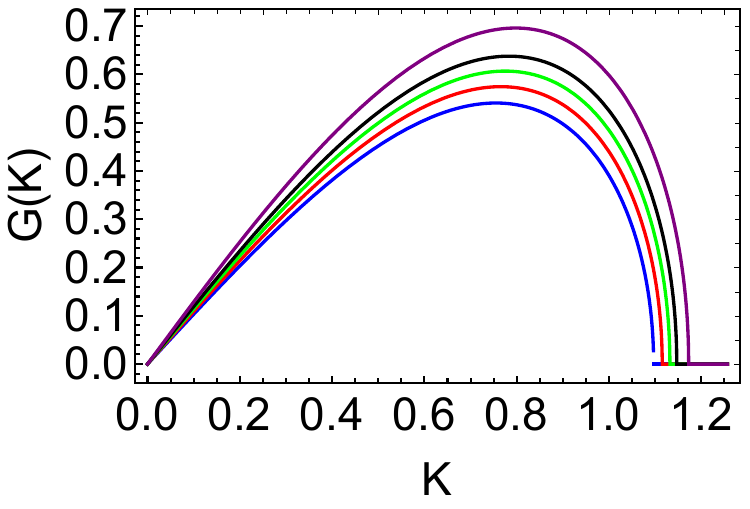}	
				\includegraphics[scale=0.33]{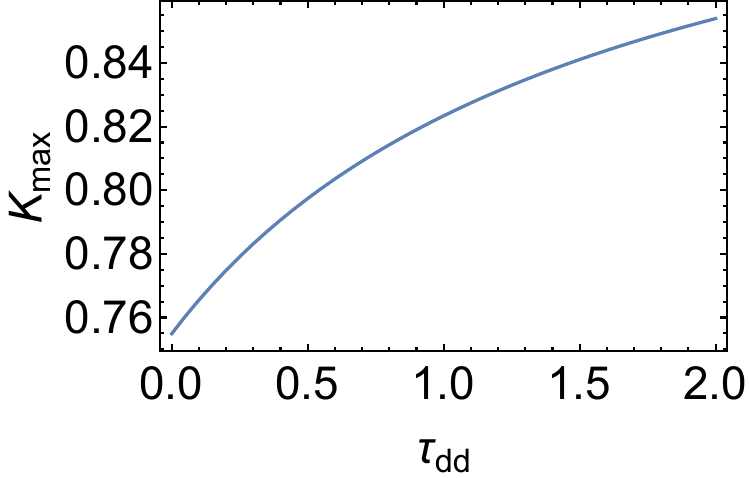}	
			\centering 
			\caption{Left panel: Variation of gain spectrum with wave number in presence of dipole-dipole interaction (DDI). Blue curve is drawn for $\tau_{dd}=0$, red curve is drawn for $\tau_{dd}=0.1$, green curve is drawn for $\tau_{dd}=0.2$, black curve is drawn for $\tau_{dd}=0.3$ and purple curve is drawn for $\tau_{dd}=0.4$. Right panel: The variation of $K_{max}$ with DDI. In the both panels, we have used $\psi_{0}=0.5, J=1, q=0.1, U=2.75, U_{1}=0.75$ and $U_{2}=0.1$.} 
			\label{fig6}
		\end{figure}
Particularly, as $\tau_{dd}$ increases, both the maximum gain and the width of the unstable wave-number band increases, indicating suppression of larger wavelength modulations. The DDI term acts as a nonlinear pressure that counterbalances cubic-quintic self-focusing nonlinearity, thereby selecting larger characteristic length scale and stabilizing the system.
	     
	    \section{Strongly localized discrete breathers}  
	    The discrete system in Eq.(9) supports an intrinsic localized mode, called discrete breathers, due to interplay between lattice coupling and non-linear effects. A strongly localized discrete breather is a spatially localized, time-periodic nonlinear excitation in a discrete lattice, whose amplitude is concentrated on a few lattice sites and decays rapidly away from the excitation center. The discrete breather solution of Eq.(9) can be obtained by employing the stationary-stead ansatz 
	    \begin{equation}
	    	\psi_{n}=\zeta_{n}e^{-i\mu t}, 
	    \end{equation} 
	    where $\mu$ is the chemical potential and $\zeta_n$ is the time-independent lattice amplitude. For a real stationary solution, the intrinsic localized mode $\zeta_n$ satisfies the following infinite system of nonlinear algebraic lattice equations:
	    \begin{eqnarray}
	    	\mu\zeta_{n}&+&J\left(\zeta_{n+1}+\zeta_{n-1} \right) +U|\zeta_{n}|^{2}\zeta_{n}-U_{1}|\zeta_{n}|^{3}\zeta_{n}\\ \nonumber
	    	&-&U_{2}|\zeta_{n}|^{4}\zeta_{n}+\sum_{m\neq n}\left(\frac{\tau_{dd}}{|m-n|^{3}} \right) |\zeta_{m}|^{2}\zeta_{n}=0. 
	    	\label{eq29}
	    \end{eqnarray} 
	    To investigate localized solutions with different spatial configurations, we approximate the infinite-dimensional lattice system by a finite set of nonlinear algebraic equations. This reduction enables us to identify discrete localized states with different topologies, including on-site and inter-site configurations. We employ the Page method \cite{f22} to initiate the search for bright localized solutions and subsequently extend the analysis to other types of discrete excitations. 
	    
	    To examine the linear stability of discrete quantum droplets, we introduce small perturbations around the stationary localized solution. The perturbed wave function is expressed as 
	    \begin{equation}
	    	\psi_{n}=\left(\zeta_{n}+h_{n}e^{-i\lambda t}+ p^{*}_{n}e^{i\lambda^{*} t}\right)e^{-i\mu t}, 
	    	\label{eq30}
	    \end{equation} 
	    where $h_{n}$ and $p_{n}$ represent the perturbation eigenmodes associated with the eigenvalue $\lambda$. The asterisk denotes complex conjugate. Substituting Eq.(\ref{eq30}) into Eq.(28) and retaining only linear terms of the perturbation yield the following eigenvalue problem in matrix representation:  
	    \begin{equation}
	    	\begin{pmatrix}
	    		L&M\\
	    		-M&-L
	    	\end{pmatrix} 
	    	\begin{pmatrix}
	    		h_{n}\\p_{n}
	    	\end{pmatrix} 
	    	=\lambda\begin{pmatrix}
	    		h_{n}\\p_{n}
	    	\end{pmatrix}
	    \end{equation} 
	   with $ L_{nm}=-A_{n}\delta_{nm}-J\left(\delta_{n,m+1}+\delta_{n,m-1} \right)-C_{nm}\left(1-\delta_{nm} \right)$ and $M_{nm}=-B_{n}\delta_{nm}-C_{nm}\left(1-\delta_{nm} \right)$.
The expression of $A_{n}$ and $B_{n}$ are given by 
\begin{eqnarray}
A_{n}&=&\mu+ 2U\zeta^{2}_{n}-\frac{5}{2}U_{1}\zeta^{3}_{n}-3U_{2}\zeta^{4}_{n}+\tau_{dd}\sum_{m\neq n}\frac{\zeta^{2}_{m}}{|m-n|^{3}},\nonumber\\
B_{n}&=&U\zeta^{2}_{n}-\frac{3}{2}U_{1}\zeta^{3}_{n}-2U_{2}\zeta^{4}_{n}.\nonumber
\end{eqnarray}
The  DDI coupling between different lattice sites is defined as $C_{nm}=\frac{\tau_{dd}\zeta_{n}\zeta_{m}}{\left|n-m \right|^{3} }$, where $m\ne n $. 
	   
	   The linear stability of the stationary solution is determined by calculating  eigenvalue $\lambda$ of Eq.(30). In particular, the presence of eigenvalues with a nonzero imaginary part indicates a dynamical instability, since the corresponding perturbations grow or decay exponentially in time. The magnitude of the imaginary part determines the associated growth or decay rate. Conversely, a purely real eigenvalue spectrum indicates the absence of exponentially growing perturbations within the linear approximation. The eigenvalue spectrum depends on the strengths of the nonlinear interactions, including the cubic, quartic, and quintic non-linearities, as well as the nonlocal DDI coupling. Consequently, the stability properties of discrete quantum droplets are strongly influenced by both the interaction parameters and the spatial structure of the localized solutions. In general, one can realize a nonlinear excitation in a discrete lattice in which the wave amplitude is concentrated on one or two lattice sites and decreases rapidly away from the center. Such localized excitations are also known as discrete breathers or Page mode. The even and odd bright quantum droplets represent two fundamental families of strongly localized discrete breathers. They differ in their spatial symmetry and in the position of their density peaks relative to the lattice sites.
	    
\subsection{Even bright quantum droplets}  
	    The even bright mode is an intersite-centered localized excitation \cite{f23}. To describe this configuration, we consider the approximate stationary lattice profile
	    \begin{equation}
	    	\zeta_{n}=A\left(...0,\alpha_{3},\alpha_{2},1,s,s\alpha_{2},s\alpha_{3},0... \right), 
	    \end{equation} 
	    where $s=\pm1$ and $|\alpha_{3}|<<|\alpha_{2}|<<1$. So, the central two sides are $\zeta_{0}=A,\, \zeta_{ 1}=sA $. For $s=1$, the two central droplets are in phase, whereas for $s=-1$, they are out of phase. The two dominant sites are separated by one lattice spacing. Therefore each central site feels $\tau_{dd}A^{2}$ from the other central site.
	    Thus the effective dominant nonlinear coefficient is
	    \begin{equation}
	    	D_{e}(A)=\left(U+\tau_{dd} \right) A^{2}-U_{1}A^{3}-U_{2}A^{4}.
	    \end{equation} 
	    The dispersion relation ($\mu-J$)  in terms of $D_{e}(A)$ is given by
	    \begin{equation}
	    	\mu= -D_{e}(A)-sJ-\frac{J^{2}}{\triangle_{e}}+\mathcal{O}(J^{3}).
	    \end{equation} 
	    where the tail site feels the two dominant sites at distances \(1\) and \(2\). Hence $\triangle_{e}=D(A)-\frac{\tau_{dd}}{8}A^{2}$. For Page approximation, we can define $D(A)=UA^{2}-U_{1}A^{3}-U_{2}A^{4}$ for the local non-linear contribution at the dominant amplitude $A$ and the small amplitudes ($\alpha_{j}, j=2,3$) are given by 
	    \begin{equation}
	    	\alpha_{2}=\frac{J}{\triangle_{e}}-s\frac{J^{2}}{\triangle_{e}},\,\,\alpha_{3}=\frac{J^{2}}{\triangle_{e}\triangle_{3e}}.
	    \end{equation}  
	    Where $\triangle_{3e}=D(A)-\frac{35}{216}\tau_{dd}A^{2}$. 
	    \begin{figure}[h]
	    	\includegraphics[scale=0.32]{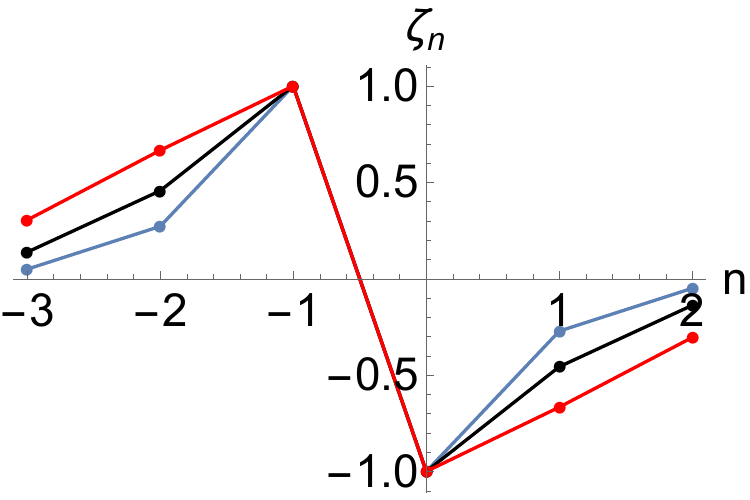}	
	    	\includegraphics[scale=0.32]{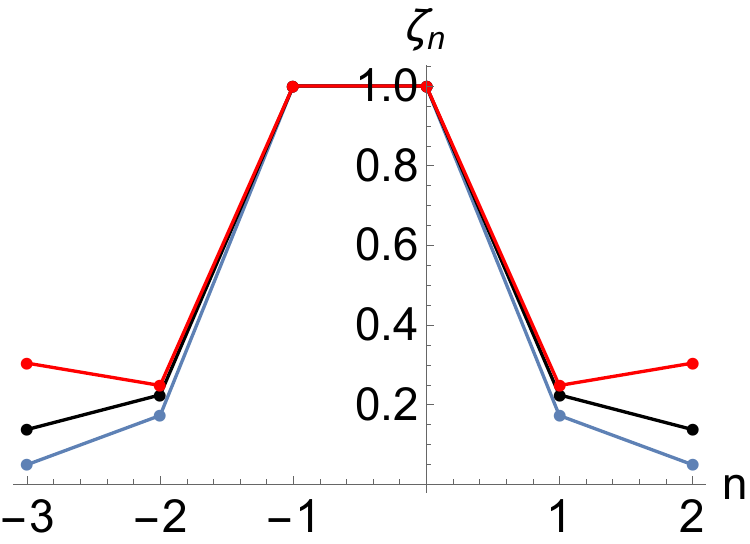}	
	    	\centering 
	    	\caption{ The even strongly localized mode profiles for $s=-1$ (left panel) and $s=+1$ (right panel). Here,  blue curve is drawn for $\tau_{dd}=0$, black curve is drawn for $\tau_{dd}=2.5$ and red curve is drawn for $\tau_{dd}=3.7$. In both panels, we take $J=0.2, U=2, U_{1}=1, U_{2}=0.1$ and $A=1$. } 
	    	\label{fig7}
	    \end{figure}  
	     
	    It is clear from Fig.\ref{fig7} that points at $n=\pm1,\,\pm2$, moving upward as $\tau_{dd}$  increases, indicating that the neighboring sites are acquiring more amplitudes. However, the value of $\zeta_{0}$ remains constant. This implies that the droplet becomes less localized (wider profile) as $\tau_{dd}$ increases. 
	    \begin{figure}[h]
	    	\includegraphics[scale=0.32]{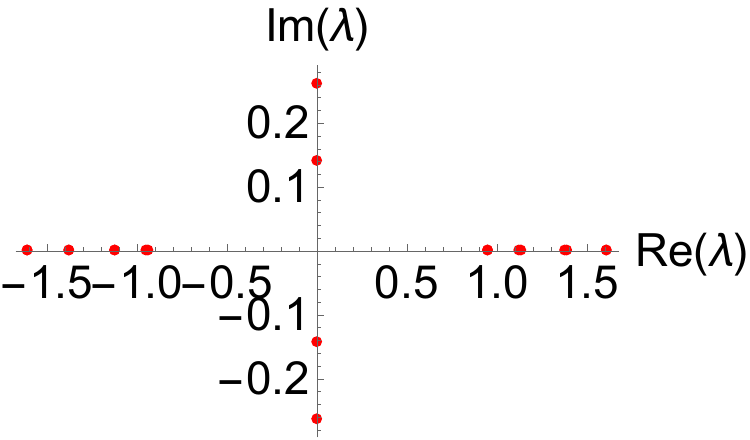}	
	    	\includegraphics[scale=0.32]{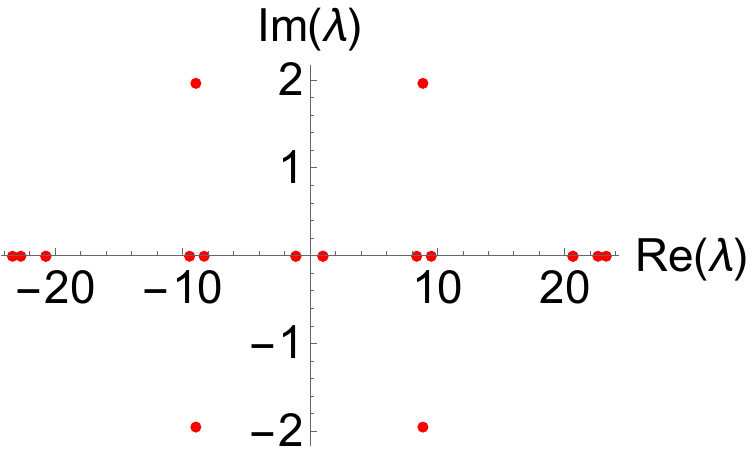}	
	    	\includegraphics[scale=0.32]{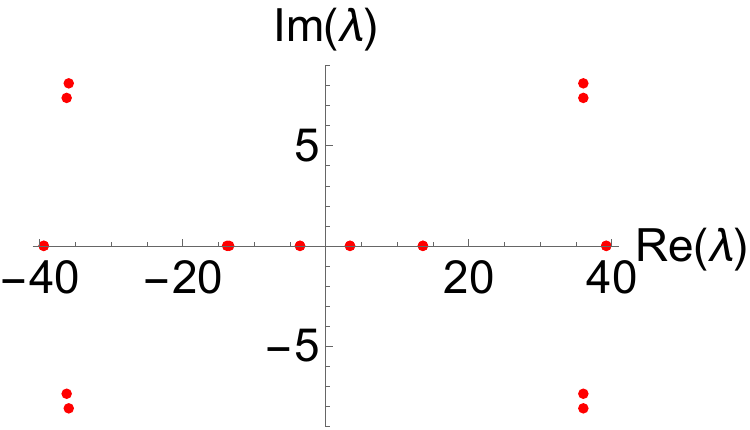}	
	    	\includegraphics[scale=0.32]{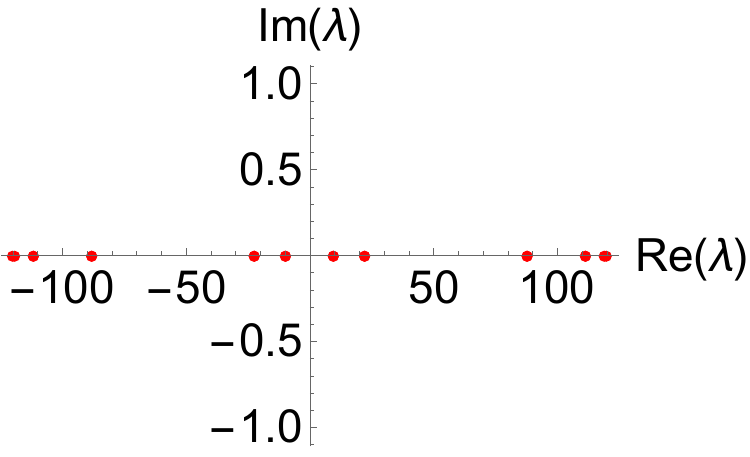}	
	    	\centering 
	    	\caption{The eigenvalue spectra for $\tau_{dd}=0$ (Upper left panel) and $\tau_{dd}=5.1$ (Upper right panel), $\tau_{dd}=5.2$(Lower left panel) and $\tau_{dd}=5.3$(Lower right panel). In all the panels, we have used $J=0.2, U=2, U_{1}=1, U_{2}=0.1$ and $A=1$.} 
	    	\label{fig7a}
	    \end{figure}  
	    
	    From Fig.\ref{fig7a} (upper left panel) it shows that in the absence of dipole–dipole interaction, the eigenvalue spectrum consists of both real and purely imaginary eigenvalue pairs. The real eigenvalues correspond to oscillatory modes, whereas the purely imaginary pair gives exponentially growing and decaying perturbations, indicating dynamical instability. For $\tau_{dd}=5.1$ and $5.2$, we get some points on the plane which imply off-axis eigenvalues. It represents a perturbation can have both oscillatory and exponential growth/decay. Interestingly, for $\tau_{dd}=5.3$, all eigenvalues align on the real axis this implies exponential instability disappears. Obviously, DDI changes the character of the instability. 
	    
 \subsection{Odd bright quantum droplets}
	    The odd bright mode represents another type of spatially localized excitation in the discrete lattice \cite{f23}. We consider the approximate stationary profile
	    \begin{equation}
	    	\zeta_{n}=B\left(...0,\beta_{2},\beta_{1},\beta_{0},s,s\beta_{1},s\beta_{2},0... \right), 
	    \end{equation} 
	    where $B$ is the amplitude of the dominant lattice sites, and the parameters satisfy $|\beta_{2}|<<|\beta_{1}|<<1$. For symmetric odd mode $s=+1$, we have 
	    \begin{equation}
	    	\beta_{0}=1, \,\,\beta_{1}=\frac{J}{\triangle_{o,+}},\,\,\beta_{2}=\beta^{2}_{1}.
	    \end{equation} 
	    The dispersion relation corresponding to $(s=+1)$ is
	    \begin{equation}
	    	\mu=-D(B)-\frac{2J^{2}}{\triangle_{o,+}},
	    \end{equation}
		where $\triangle_{o,+}=D(B)-\tau_{dd}B^{2}$ and $D(B)=UB^{2}-U_{1}B^{3}-U_{3}B^{4}$. For asymmetric odd mode, we have 
		\begin{equation}
			\beta_{0}=0,\,\,\beta_{1}=1,\,\, \beta_{2}=\frac{J}{\triangle_{o,-}}.
		\end{equation}  
		Where $\triangle_{o,-}=D(B)+\frac{\tau_{dd}}{8}B^{2} $.
		The dispersion relation corresponding to $(s=-1)$ is 
		\begin{equation}
			\mu=-D(B)-\frac{\tau_{dd}}{8}B^{2}-\frac{J^{2}}{\triangle_{o,-}}.
		\end{equation} 
		\begin{figure}[h]
			\includegraphics[scale=0.32]{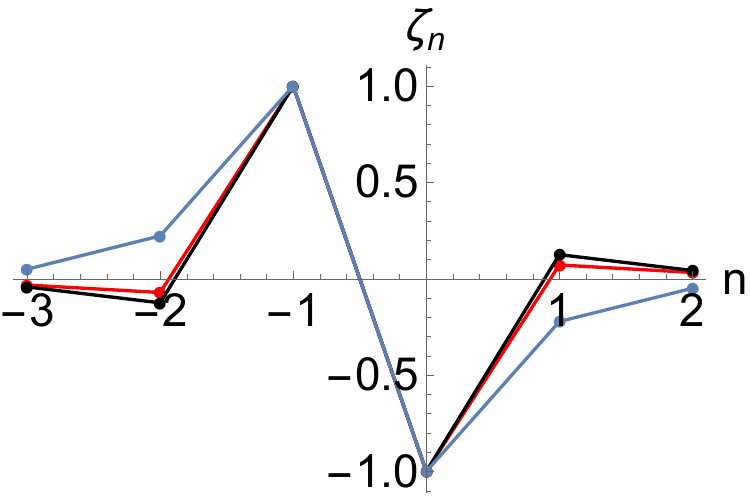}	
			\includegraphics[scale=0.32]{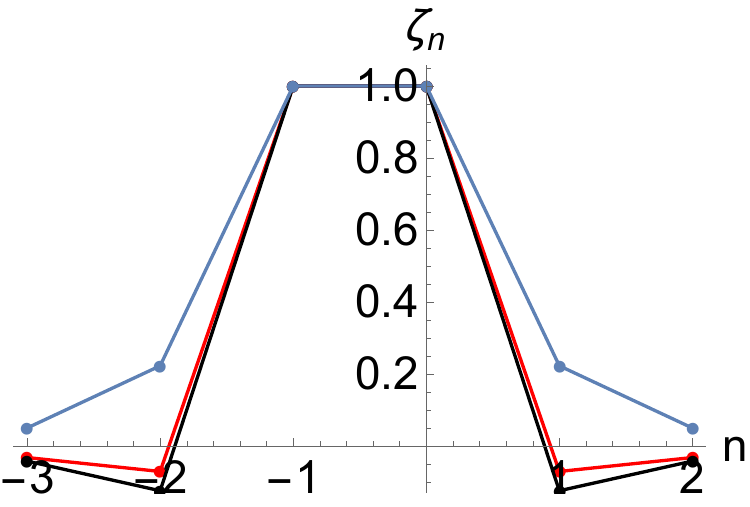}	
			\centering 
			\caption{The odd strongly localized mode profiles  for $s=-1$ (left panel) and  $s=+1$ (right panel). In both panels,  blue curve is drawn for $\tau_{dd}=0$, black curve is drawn for $\tau_{dd}=2.5$ and red curve is drawn for $\tau_{dd}=3.7$. Other parameters are taken as $J=0.2, U=2, U_{1}=1, U_{2}=0.1$ and $A=1$.} 
			\label{fig8}
		\end{figure}  
		It is clear from Fig.\ref{fig8} that points at $n=\pm1,\,\pm2$, moves downward as $\tau_{dd}$  increases, signifying that the localization of an odd bright QD becomes stronger with the increase of $\tau_{dd}$. The effect of DDI on even bright QD is diametrically opposite to that of odd bright QD.
		\begin{figure}[h]
			\includegraphics[scale=0.32]{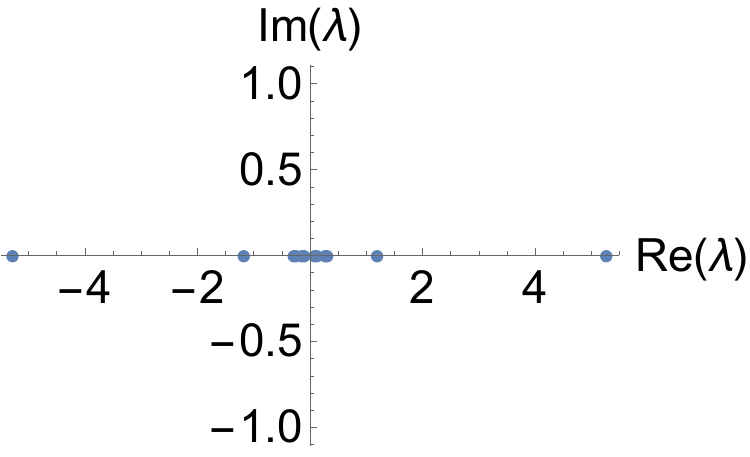}	
			\includegraphics[scale=0.32]{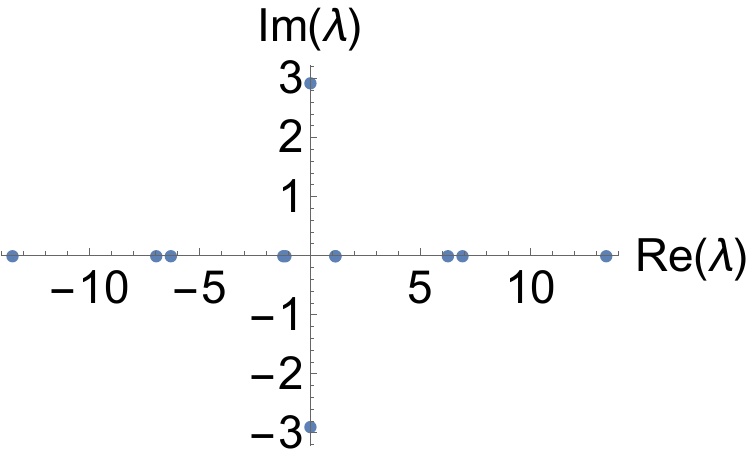}	
			\centering 
			\caption{The eigenvalue spectra for $\tau_{dd}=0$(Left panel) and $\tau_{dd}=5.5$ (Right panel). In both panels, we have taken $J=0.2, U=2, U_{1}=1, U_{2}=0.1$ and $A=1$. } 
			\label{fig9}
		\end{figure} 
		
		The eigenvalue spectrum of odd bight QD is shown in Fig.\ref{fig9}. It is clear that, in absence of DDI the exponential instability disappears because the imaginary parts of the eigenvalues vanish. Interestingly, as the DDI strength increases, the eigenvalue spectrum exhibits modes along both the real and imaginary axes. This suggests that the DDI significantly modifies the stability characteristics of the odd bright quantum droplets, giving rise to both oscillatory and exponentially growing or decaying perturbation modes. 
		 
		\section{Conclusion} 
		We consider a dipolar Bose-Einstein condensates with quantum fluctuation in deep optical lattice within the frame work of quasi-one-dimensional geometry. This system leads to formation of quantum droplet due modulation instability. We study the effects of dipole-dipole interaction and mean-field  interactions on the modulation instability gain spectrum. It is seen that the maximum gain increases as dipol-dipole interaction increases  for any fixed value of quintic interaction. However, this  maximum gain value decreases if  quintic interaction becomes relatively large. We also calculate gain spectrum for various values of quantum fluctuation keeping diople and mean-field interaction fixed and show that the maximum gain decreases with increase of fluctuation.
		
		We have investigated stability of strongly localized discrete breathers using Page method. It is seen that eigenvalue spectrum of discrete quantum droplet breather depends sensitively on the strength of dipole-dipole interaction. Particularly, all the eigenvalues for $\tau_{dd}\approx 0$ and $\tau_{dd}\ge 5.3$ lie on either real or imaginary axis signifying instability of the breathers.

\subsection*{Acknowledgement}  
Sk Siddik would like to thank   Department of Physics, Kazi Nazrul University, Asansol for providing necessary facility for completing this work. 
\subsection*{Statements and Declarations}
 \begin{itemize}
  \item[•] Funding : We have not  received any funding for conducting this study.
 \item[•]  Competing interests: We have no competing interests to declare that are relevant to the content of this article
 \item[•] Availability of data and material: We declare that the data supporting the findings of this study are available within the paper.
 \end{itemize}

	\end{document}